\documentclass[onecolumn]{aastex631}
\usepackage{xcolor} 
\usepackage{multirow} 
\usepackage{longtable} 
\usepackage{booktabs} 
\usepackage{color} 
\usepackage{physics} 

\newcounter{magicrownumbers} 

\received{October 12, 2026}
\revised{December 11, 2026}     
\accepted{December 18, 2026}
\submitjournal{The Astrophysical Journal Letters}
\shorttitle{Reaccreting White Dwarfs}  
\shortauthors{Sion et al.}
\graphicspath{{./}{figures/}}

\begin{document}


\title{{\bf 
Accretion, Diffusion and Re-Accretion by the White Dwarfs in Dwarf Novae Below the CV Period Gap
}
}

\correspondingauthor{Edward M. Sion} 
\email{edward.sion@villanova.edu} 

\author[0000-0003-4440-0551]{Edward M. Sion}
\affiliation{Department of Physics and Planetary Science, Villanova University, Villanova, PA 19085,  USA}

\author[0000-0002-4806-5319]{Patrick Godon}  
\affiliation{Department of Physics and Planetary Science, Villanova University, Villanova, PA 19085,  USA} 

\author{Warren M. Sparks} 
\affiliation{ 210 La Mesa Lane, Georgetown, TX 78628, USA} 

\begin{abstract}
	Using reliable CV white dwarf masses and surface temperatures made possible by Gaia parallaxes, we have examined the N/C anomaly and suprasolar metal abundances detected in the gas accreting onto the CV white dwarfs from the Roche lobe-filling M dwarf donor stars in dwarf novae below the CV period gap. We find that the origin of the heavy elements in the M dwarf donor stars likely originated from the WD nova explosion itself, which enveloped the donor in a brief nova common envelope, thus contaminating the donor with heavy elements from CNO processing and proton capture reactions on seed nuclei outside the hot CNO reactions. This appears to confirm the theoretical scenario of \citet{sio14} and \citet{spa21} and may resolve the puzzle of how overabundances of heavy metals are detected in unevolved M dwarf companion stars. 
\end{abstract}

\section{{\bf Introduction}} 

The chemical abundances of white dwarfs (WDs) in cataclysmic variables (CVs) have been derived largely from high quality HST and FUSE spectra. However, with the availability of Gaia precision parallaxes, a new era of reliable physical parameters for the accreting WDs in CVs has emerged \citep{pal17,pal22,god21,god22,god23,god24}.  
The observed absorption lines of metals are fitted with NLTE model atmospheres with rotationally broadened theoretical line profiles leading to secure WD masses, surface temperatures, rotational velocities  
$V_{\sin{i}}$, and the first set of chemical abundances. The abundances present an overall picture
of abundance patterns and abundance anomalies and is the focus of this Letter.

The most telling characteristics of the abundances has been their sub-solar
metallicity values for some elements, suprasolar abundances in other elements, and
variations in the mix of ion species from system to system. If the replacement time of
the accreted atmosphere is shorter than the diffusion timescales of the accreted ions,
then the surface abundances would tend to reflect the composition of the infalling
matter from the donor star. There is little reason to expect the secondary mass donor
stars to have sub-solar metallicity, with the exception of subsolar carbon from CNO
processing. Rather, one expects that the effects of diffusion are, for the most part,
responsible for these subsolar abundances. At temperatures below 20,000 K, the effect of 
radiative forces levitation on the chemical abundances   is unimportant \citep{chay1,chay2}.

\section{{\bf Accretion, Diffusion and Re-Accretion}}   

In Table 1, we have tabulated those chemical abundances associated with
with CV WDs that reveal a large ratio of N/C due to CNO thermonuclear processing.
Large N/C ratios (discovered by their strong N\,{\sc v} emission and weak or absent 
C\,{\sc iv} emission) were initially reported among 14 magnetic and non-magnetic systems
by  \citet{gan03} 
and references therein. The number of such CVs at the present 
time has substantially increased, comprising 15\% (or more) of all CVs. 
Since these N/C values were inferred from emission line ratios presumably forming in
the disk, BL or accretion column, they should originate in the secondary. Indeed, if
CNO-processed material from the stripped-down core of the secondary flows
through the accretion disk or column onto the WD, then the surface abundances
of the WD should manifest the same N/C anomaly which originated in the
secondary donor’s eroded core. 
\citet{sch02} and \citet{pod03} showed that CV binaries originally consisted of a mass donor more massive than the current WD, 
in a rapid phase of unstable thermal timescale mass transfer (hereafter TTMT).  
\citet{sch02} predicted that the secondaries in such systems should be hotter 
than expected for their orbital periods. That is exactly what one observes in systems 
having evolved donors that therefore have undergone significant nuclear evolution when 
they were initially more massive in the past.

\begin{center}
{\bf Table 1: CVs with  UV Spectroscopic Evidence of Overabundances} \\  
\begin{small}  
\begin{tabular}{llcccclc}
\hline  
system & $P_{\rm orb}$ & $M_{\rm wd}$           &  $T_{\rm wd}$     &   [C]               &   [N]         & chemical over-abundances                &  Reference    \\             
name   & (min)         & $(M_\odot)$            &    (K)            &  (solar)            & (solar)       & ~~~~~~~~~~~~~~~(solar)                               \\    
\hline 
V485 Cen  & 59      &   $0.70^{+0.11}_{-0.10}$  &  15,200$\pm$313   & 0.1$\pm$0.05        & 30$\pm$5      & [Al]=10$\pm$5  [Si]=3.5$\pm$1.5 [Fe]=15$\pm$3  & [1]         \\   
BW Scl 	  & 78.2    &   $1.05\pm0.05$           &  15,830$\pm$261   & 1.0$^{+1}_{-0.5}$   & 5$\pm$1       & [Mg]=3$\pm$2   [Al]=5$\pm$1     [Fe]=3$\pm$2   & [2]       \\  
GW Lib	  & 78.76   &   $0.84\pm0.05$           &  17,500$\pm$1,500 &                     &               & [Mg]=3$\pm$0.5 [Al]=3$\pm$0.5   [Fe]=15$\pm$2  & [3,4]   \\  
GZ Ceti	  & 79.7    &   $0.62^{+0.08}_{-0.09}$  &  14,430$\pm$276   & 0.1$\pm$0.005       & 15$\pm1$      & [Mg]=3$\pm$1   [Al]=3.0$\pm$0.5                & [5]       \\    
SW UMa    & 81.8    &   $0.51^{+0.12}_{-0.11}$  &  13,875$\pm$480   & 0.025$\pm$0.01      & 0.07$\pm$0.02 & [Al]=0.3$\pm$0.05                              & [2]       \\  
BC UMa    & 90.15   &   $0.45^{+0.09}_{-0.08}$  &  14,538$\pm$351   & 0.2$\pm$0.05        & 0.3$\pm$0.1   & [Al]=2.5$\pm$0.5                               & [2]       \\  
VW Hyi 	  & 107	    &   $0.87^{+0.06}_{-0.07}$  &  21,538$\pm$235   & 0.6$\pm$0.4         & 7$\pm$2       & [Al]=2$\pm$0.5 [P]= 20$\pm$2                   & [2]       \\  
QZ Ser	  & 119.75  &   $0.77^{+0.09}_{-0.08}$  &  15,893$\pm$225   & 0.05$\pm$0.02       & 15$\pm$2      & [Mg]=5$\pm$1   [Al]=3$\pm$1     [Fe]=12$\pm$2  & [5]         \\  
IR Com	  & 125.3   &   $1.00^{+0.06}_{-0.07}$  &  17,860$\pm$180   & 1.0$^{+1.0}_{-0.5}$ &               & [Al]=5$\pm$1   [Si]=1$\pm$0.5   [Fe]=4$\pm$1   & [1]          \\  [3pt]   
\hline 
\end{tabular} 
\\ 
\vspace{0.2cm} 
GW Lib is a pulsating CV WD with 6 HST spectra yielding single and two temperature fits ranging from 13,000K to 17,500K.
IR Com has no detected N on the white dwarf and a C abundance consistent with solar C.
GW Lib has no data on the abundance of N or C.
References: 1 - \citet{god22} ; 2 - \citet{god24} ; 3 - \citet{sio23} ; 4 - \citet{szk02} ; 5 - \citet{god23}.  
\end{small}
\end{center}

However, for DNe below the CV period gap, the donors are virtually all unevolved M dwarfs. We have included in Table 1 the systems GZ Ceti, QZ Ser and V485 Cen even though they have evolved donors but their surface temperatures are well below 20,000K. Mindful that the M dwarf donor stars with present masses of 0.1 or 0.2 $M_\odot$ may not have been born with that small mass, but at least in their present state, they could never reach temperatures high enough to undergo CNO burning and nucleosynthesis of heavy elements in anomalous abundances. Hence, the overabundance of heavy elements likely originated in the accreting WDs during nova episodes when a breakout shock from the nova explosion leads to expansion of the heated WD 
\citep{sio14,spa21}. The bloated WD briefly envelops the M dwarf donor star in a nova common envelope (NCE), contaminating the donor with heavy elements 
synthesized during each nova explosion. Thus, the M dwarf exhibits anomalous abundances in consequence of hot CNO 
burning and proton captures outside the hot CNO cycle, re-accreted by the WD during the time interval between classical novae. Therefore, the suprasolar abundances of heavy elements like aluminum, magnesium and phosphorus seen in Table 1 were synthesized originally in a WD that underwent classical nova explosions, contaminating the M dwarf donor star and the donor then transferring the nova-contaminated gas back to the WD. This process appears to confirm the scenario of \citet{sio14} and \citet{spa21}. The contamination of the donor by the brief NCE leads to re-accretion of this material back into the WD.  

\section{{\bf Diffusion and Accretion Calculations}}  
       
Note that all but two (IR Com and GW Lib) of the nine systems in Table 1 exhibit the N/C anomaly and all have above solar chemical abundances of metals, 
most notably, aluminum, a well-known nucleosynthetic element produced 
in nova explosions and also magnesium which is produced in nova 
explosions normally associated with the massive ONeMg cores of CV WDs. 
The CV WDs in V485 Cen, BW Scl, and QZ Ser reveal 5 and 10 times solar abundances 
of Al. This relatively large abundance of aluminum points to classical novae 
as a possible source of Al in the galaxy and possibly also in the solar system. If true, then classical novae contribute some fraction of the Al abundance along with the larger Al contribution from the core collapse supernovae of massive stars \citep{zim,vas}.
  
In Table 1, the typical surface temperatures for the WDs in the dwarf 
novae below the period ($P_{\rm orb} < 120$ minutes) center around 15,000K. Therefore, we regard a WD with  $T_{\rm eff} = 15000$K, $\log{g}= 8$ as a suitable representative of CV WDs below the period gap to
further explore the accretion diffusion and re-accretion process.
The diffusion velocity $V_{\rm diff}$, diffusion timescales, and steady 
state accretion-diffusion equilibrium for accreted ions onto WDs           
in binaries have been computed for Roche lobe-detached binaries like 
Feige 24 \citep{sio84} and for the case of the pre-intermediate polar (IP) CV V471 Tauri \citep{sio98}. More recently, diffusion velocities 
and diffusion timescales have been explored by a host of 
investigators studying the accretion from tidally disrupted asteroidal, 
cometary and planetary debris disks accreting onto the WD  
remnants of exoplanetary systems that survived the heavy mass outflow 
from former asymptotic giant branch objects 
\citep{jura,koe09,debes}.  

In our calculations, we take the aluminum abundance to be 5 times solar 
as in IR Com \citep{god24}. For this letter, we follow the treatment of \citet{koe09} but applied to accretion onto a WD from a donor star in a CV instead of from an asteroidal, cometary or planetary debris disk.
For the structure of our representative DAZ WD with $T_{\rm eff }= 15,000$K, log g = 8, we used parameters from the calculated LTE model grid of \citet{ber92}. The models are hydrogen-line blanketed, assume a pure hydrogen composition with convection treated in the standard mixing length theory. Model parameters at the base of the convection zone have a temperature of $\sim$30,000K. The temperature profile increases from 15,000~K at the surface to 30,000K at the base of the convection zone. At this temperature, $\sim$30,000K, Al is 
primarily doubly ionized (Al\,{\sc iii}). 

The diffusion timescales for accreted metals requires knowledge of the 
diffusion velocity of accreted atoms, and the binary diffusion coefficient 
for that element Al in the background hydrogen-rich gas. 
Heavy elements are stratified by downward diffusion and sink 
according to their mass and ionization states. Aluminum 27 behaves 
almost identically to Si because they share highly comparable mass-to-charge ratios in CV WDs.

The diffusion velocity of a trace element (in our case aluminum), 
denoted by Al in a dominant background hydrogen gas, H, is given by \citep{paq1,paq2} 

\begin{equation}
	V_{\rm diff} (Al) = D_{H,Al} \left[ -\left( \dv{\ln{c}}{r} \right) + ( m_{Al} - A_{Al} m_p ) \frac{g}{kT} + \alpha_T \left( \dv{\ln{T}}{r} \right)  \right]
	\label{eq1} 
\end{equation} 

and the binary diffusion coefficient $D_{H,Al}$ corresponding {\bf to} trace Al in an H-dominated background gas is given by
\begin{equation} 
	D_{H,Al} =  \frac{ 3 (2 kT)^{5/2} }{ 16  ( \pi \mu )^{1/2}  n Z_H^2 Z_{Al}^2 e^4 A_{H,Al} (x)  } 
	\label{eq2} 
\end{equation}
where $\mu$ is the reduced mass of hydrogen (H) and aluminum (Al) ($m_{Al} m_H/(m_{Al} + m_H)$), 
$A_{Al}$ is a factor accounting for the mean ionic charge of $Al$ and the upward directed electric field created by the small separation of electrons from the more massive background protons, $A_{H,Al(x)}$ is the Coulomb interaction integral which accounts for long range screening effects in the gas, 
$n$ is the total number density of the background hydrogen gas, $e$ is the electron charge, 
$Z_H$ and $Z_{Al}$ are the ionic charges of $H$ and $Al$.  
Because we are dealing with the diffusion of a trace element $Al$ in a dominant background 
gas, $H$, the first term in the square brackets on the RHS of eq.(1) is the aluminum concentration 
gradient which is essentially zero due to the highly efficient convective mixing of a trace gas. 

As the accreted gas enters the top of the convection zone, the diffusion 
timescale is the time it takes for an Al ion to leak out of the bottom 
of the convection zone. Since at $T_{\rm eff} = 15,000$K, log g = 8, an accreting DAZ WD has a convection zone which is very shallow in depth, the diffusion timescale for aluminum is 
\begin{equation} 
	\tau_{\rm diff} (Al)  = \frac{ M_{\rm cvz} }{4\pi r_b^2 \rho_b  V_{\rm diff} (Al) } 
\end{equation} 
where $M_{\rm cvz}$ is the mass of the convection zone gas, $r_b$ is the radius 
at the bottom of the convection zone where in virtually all cases of diffusion 
studies, the diffusion timescale of an atom or ion is widely taken to be the rate 
at which it leaves the bottom of the convection zone 
\citep[][and references therein]{koe09}, and $\rho_b$ is the gas density at the base of the convection zone. Since the Al ions rapidly leak out the bottom of the shallow convection zone, 
the fact that we still see evidence of detected Al 
in our HST spectra strongly implies that accretion-diffusion equilibrium, 
i.e. a steady state, has been achieved.

The mass of the convection zone $M_{\rm cvz} \sim 10^{-15}M_\odot$ where $M_\odot = 1.989 \times 10^{33}$~g which yields
$M_{\rm cvz} = 1.99 \times 10^{18}$~g. 
The solar Al mass fraction  is $X_{Al} = 8 \times 10^{-5}$. 
Since our test model DAZ has 5 times solar Al abundance, the Al mass fraction in the accreting gas, 
$X_{Al} = 5 \times 8 \times 10^{-5 }= 4 \times 10^{-4}$. 
The total mass of Al in the convection zone is simply 
$M_{Al} = X_{Al} M_{\rm cvz} \approx 8 \times 10^{14}$~g.
Inserting the above numerical values into equation (2) we find the binary diffusion coefficient $D_{H,Al} = 4.6 \times 10^2 $cm$^2$/s. 

The mass accretion rate of Al is given by
\begin{equation} 
\dot{M}_{Al} = \frac{ M_{\rm cvz} \times  X_{Al} }{  \tau_{\rm diff}  (Al) } 
\end{equation} 
where $\dot{M}_{Al}$ is the steady-state accretion rate of Al 
(in grams per second), $M_{\rm cvz}$ is the total mass of the WD's outer 
convection zone. For our DAZ model WD at 15,000K and log g = 8, 
this convective layer is extremely shallow ($\sim 10^{-15}M_\odot$), $X_{Al}$ is the 
mass fraction of observed Al within that layer, derived from fitting the Al absorption lines 
in our HST COS UV spectra, and $\tau_{\rm diff} (Al)$ is the diffusion timescale $\tau_{\rm diff} (Al)$ 
at the base of the convective layer. 
For our DAZ model with $T_{\rm eff} = 15,000$K, log g = 8, the diffusion timescale of an 
Al ion is $\approx 3.45 \times 10^5$~s ($\sim4$~days). 
From equation (1), after dropping the concentration gradient on the RHS, 
$V_{\rm diff}(Al) = 0.470 $cm/s, 
inserting the appropriate numerical values for $\tau_{diff} (Al) = 3.45 \times 10^5$~s 
and the total mass of Al, $M_{Al} = 8 \times 10^{14}$~g,
the steady state mass accretion rate of Al atoms is $\dot{M} (Al) \approx 2 \times 10^9 $g/s. 

Once the Al atoms leave the bottom of the convection zone, they encounter much higher densities  
and pressures which greatly reduces the diffusion velocity. This Al-rich material may build a significant layer of Al-rich gas which could have important physical consequences on the thermonuclear processes leading up to a nova explosion and future novae explosions. However, based upon the aluminum accretion rates and total Al masses, the degree of enrichment to 5 and 10 times solar that we find cannot be reached from a single nova or even a few classical nova explosions.

\section{{\bf Conclusions}}

For the DNe below the CV period gap, the donors are virtually all unevolved M dwarfs. Hence, 
the overabundance of heavy elements had to originate in the accreting WDs during nova episodes when a breakout shock from the nova explosion leads to expansion of the heated WD \citep{sio14,spa21}. The bloated WD briefly envelops the M dwarf donor star in a NCE, contaminating the donor with heavy elements synthesized during each nova explosion. Thus the M dwarf exhibits anomalous abundances in consequence of hot CNO burning and proton captures outside the hot CNO cycle,  re-accreted by the WD during the time interval between classical novae. Since the diffusion velocities of Al and other accreted ions greatly decrease, increasing the diffusion timescale up to thousands of years or longer, further diffusion into the fully degenerate core is impeded by increasingly higher densities and electron degeneracy pressure. After each nova explosion, the amount of Al contaminating the donor increases the degree of contamination of the donor M dwarf. When the donor transfers this nova-contaminated gas via Roche lobe overflow, it is reaccreted by the white dwarf and the cycle goes on.

 A single nova event or even several could not lead to the degree of enrichment of the donor with Al up to a factor of 5 or 10. This same process, after hundreds or even thousands of classical nova cycles should lead to a substantial layer of Al, accumulated in the transition region between the degenerate C-O core and the non-degenerate envelope. The consequences of the build up of a substantial Al layer in the transition region could influence the strength of the nova explosion in each successive nova event. Tests of this possibility requires long term multi-nova cycle accretion simulations which are beyond the scope of this Letter.

\begin{center} 
{\bf Acknowledgements}  
\end{center}            
This research is supported by the National Aeronautics and Space Administration (NASA) 
under grant number 80NSSC25K7579 issued through the Astrophysics Data Analysis Program (ADAP)
to Villanova University.


\begin{center} 
{\bf{ ORCID iDs}} 
\end{center} 
Patrick Godon {\includegraphics[height=0.85em]{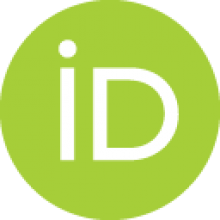}} \url{https://orcid.org/0000-0002-4806-5319}  \\ 
Edward M. Sion {\includegraphics[height=0.85em]{orcid-ID.png}} \url{https://orcid.org/0000-0003-4440-0551} \\




\end{document}